\documentclass[10pt,twocolumn,twoside]{opticajnl}

\journal{opticajournal}
\setboolean{shortarticle}{true}

\title{Observation of a periodic momentum space vortex-antivortex lattice from a triad polariton condensate}

\author[1]{Soohong Choi}
\author[1]{Hyungdo Lee}
\author[1,2]{Daegwang Choi}
\author[3]{Olha Bahrova}
\author[4,\ddag]{Sergei Koniakhin}
\author[1,\dag]{Yong-hoon Cho}
\author[1,*]{Hyoungsoon Choi}

\affil[1]{Department of Physics, Korea Advanced Institute of Science and Technology (KAIST), Daejeon 34141, Republic of Korea}
\affil[2]{Department of Physics and Semiconductor Science, Gachon University, Seongnam 13120, Republic of Korea}
\affil[3]{PHOTON-N2, Institut Pascal, Université Clermont Auvergne, CNRS, Clermont INP, Clermont-Ferrand, France}
\affil[4]{Center for Theoretical Physics of Complex Systems, Institute for Basic Science (IBS), Daejeon 34126, Republic of Korea}
\affil[$\ddag$]{Present address: Independent Researcher}
\affil[$\dag$]{yonghcho@kaist.ac.kr}
\affil[*]{h.choi@kaist.ac.kr}

\begin{abstract}
While phase-locked polariton condensates can form macroscopic vortex lattices in real space, their spatial extent is fundamentally limited by the pumping geometry. Here, we demonstrate that this constraint is lifted in momentum space, where three phase-locked exciton-polariton condensates alone generate a vortex--antivortex lattice. By projecting three equidistant non-resonant pumping spots in an equilateral triangle geometry onto a GaAs-based microcavity, we induce a discrete and ballistic exciton-polariton phase-locked state in real space. We theoretically and experimentally show that this spatially phase-locked triad geometry yields a triangular lattice in reciprocal space and exhibits a phase winding of $\pm 2\pi$ around every $K$ and $K'$ point, establishing a periodic vortex-antivortex lattice across the reciprocal space. The period of the vortex-antivortex lattice is adjustable, requiring only the engineering of the pump beam. This work demonstrates how discrete phase-locking in real space maps onto an extended complex topological network in momentum space.
\end{abstract}

\begin{document}

\maketitle


\suppressfloats[t]

\setcounter{topnumber}{0} 
\begin{figure}[t]
\centering
\includegraphics[width=\linewidth]{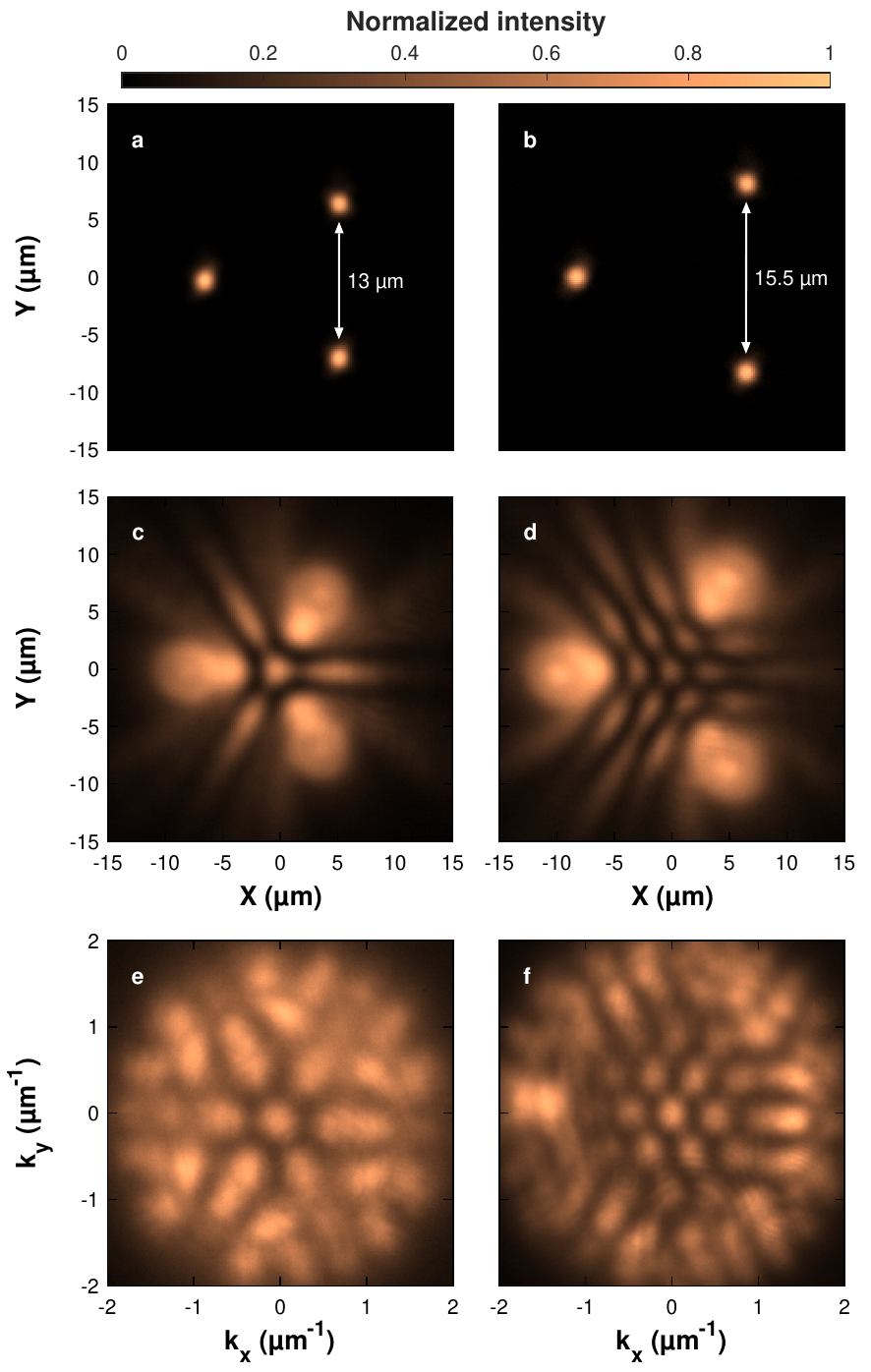}
\caption{Real- and momentum-space emission. (a), (b) Real space intensity profile for the pumping laser, located at the vertices of an equilateral triangle with side length $d = 13$~\textmu m and $d = 15.5$~\textmu m, respectively. (c), (d) Corresponding real space polariton emission with 1.8~$P_\mathrm{th}$, showing interference between the condensates. (e), (f) Corresponding momentum space PL. }
\label{fig:1}
\end{figure}

\begin{figure}[t]
\centering
\includegraphics[width=\linewidth]{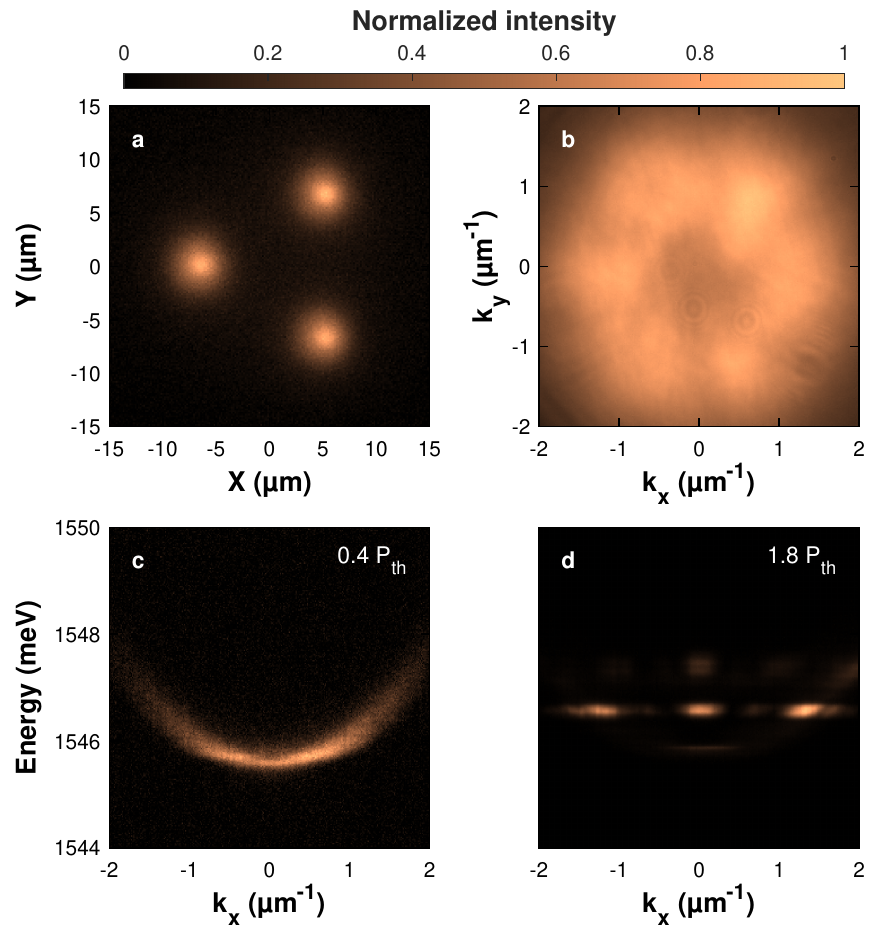}
\caption{PL below threshold. (a) Real space polariton emission under the excitation geometry of Fig.~\ref{fig:1}(a) with 0.4~$P_\mathrm{th}$ power pumping. (b) Corresponding momentum space PL. (c) Dispersion obtained along $k_y = 0$ below threshold pumping. (d) Dispersion obtained from Fig.~\ref{fig:1}(e) along $k_y = 0$.}
\label{fig:2}
\end{figure}

\begin{figure}[t]
\centering
\includegraphics[width=\linewidth]{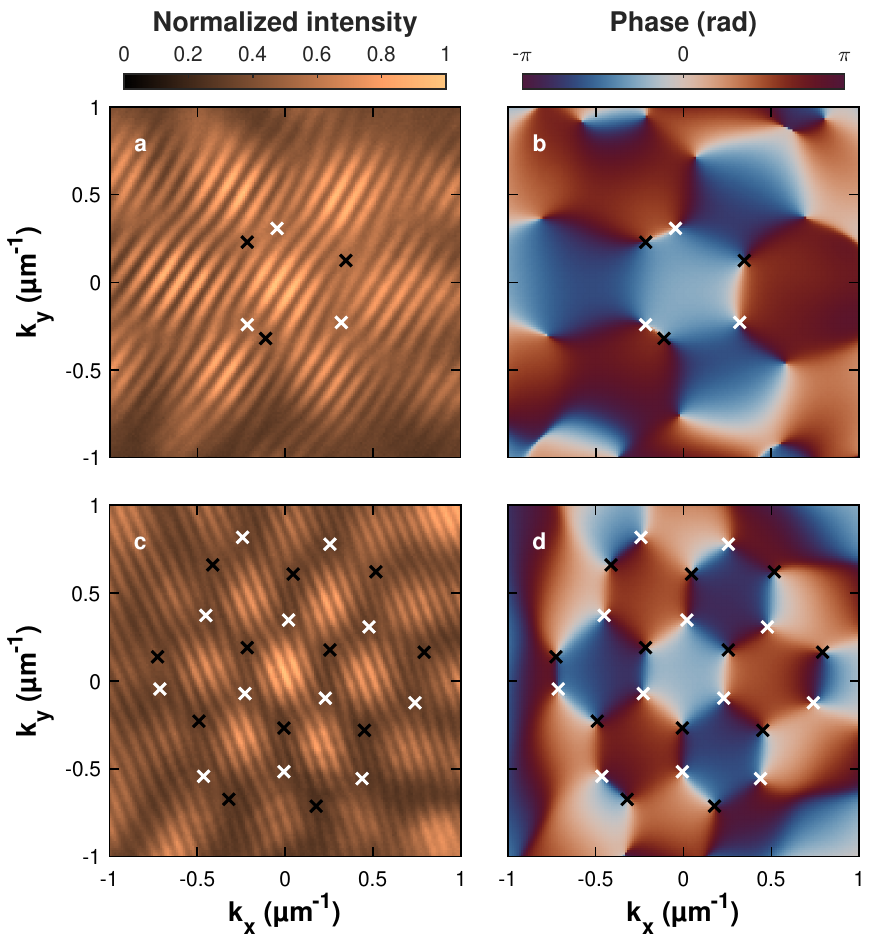}
\caption{Momentum space vortex mapping. (a) Experimentally measured momentum space interference image for $d = 13$~\textmu m, magnified in the center. The crosses mark the nearest six phase singularities with topological charges $+1$ (black cross) and $-1$ (white cross), respectively. (b) Reconstructed phase map extracted from (a). (c), (d) The same quantities for $d = 15.5$~\textmu m, with the nearest 24 phase singularities marked.}
\label{fig:3}
\end{figure}

\begin{figure}[t]
\centering
\includegraphics[width=\linewidth]{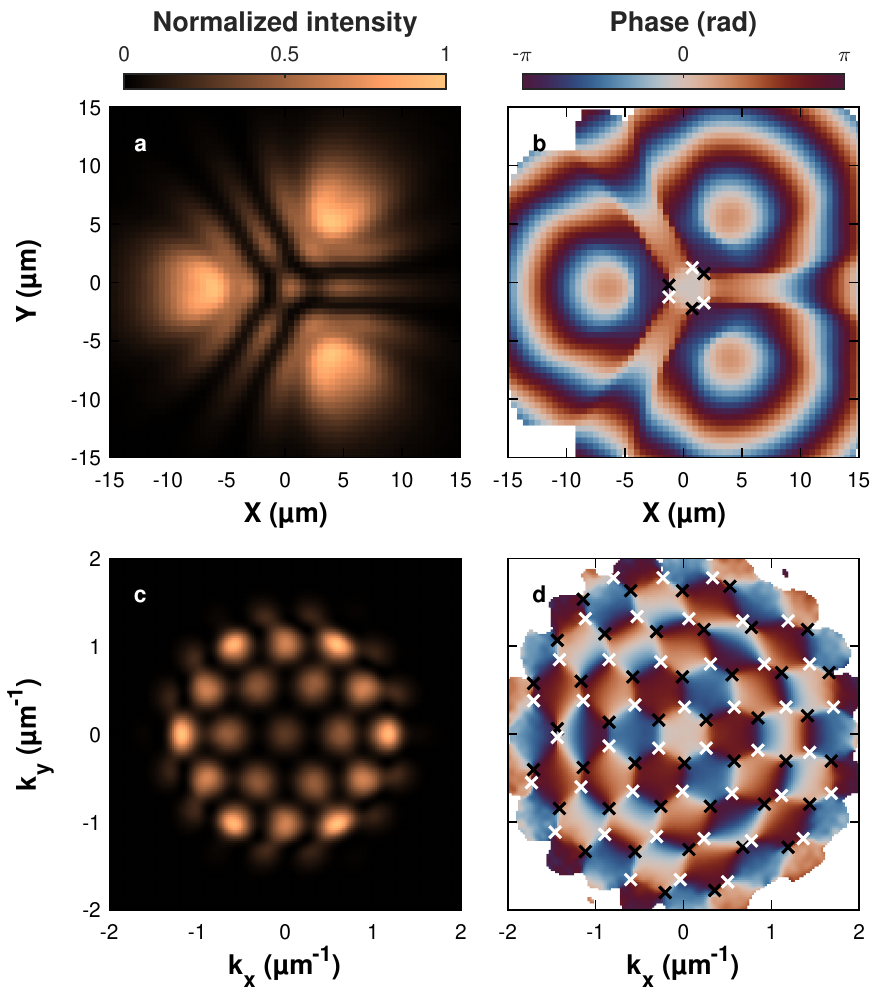}
\caption{Simulated creation of the vortex lattice. (a) Simulated real space intensity for $d = 13$~\textmu m. (b) Calculated phase map of real space for in-phase coupled condensates at each vertex. (c) Simulated momentum space intensity obtained by Fourier transformation of (a) and (b). (d) Simulated phase map of momentum space.}
\label{fig:4}
\end{figure}

A quantum fluid in its ground state is described by a single macroscopic wave function for the entire system. Because the wave function must be single-valued, its phase can only wind by an integer multiple of $2\pi$ around a phase singularity, which leads to the quantized vortex. This constraint makes the vortex a topological object, robust against perturbations \cite{Feynman1955}.

Quantization also has a striking consequence when the winding exceeds $2\pi$. Because the energy of a vortex grows with the square of its winding number, a multiply quantized vortex is unstable and breaks into singly quantized vortices \cite{Shin2004}. Interactions between these vortices then arrange them into a regular lattice, as in the Abrikosov lattice of type-II superconductors \cite{Abrikosov1957} and the vortex lattices of rotating superfluids \cite{AboShaeer2001}. In exciton-polariton fluids, where the superflow is proportional to the phase gradient, it has recently been shown that carefully arranged flows can even produce a lattice of vortex--antivortex pairs with zero net vorticity \cite{Cookson2021}. Such lattices, however, are limited by the geometry of the system that creates them.

This limitation is particularly clear in polariton condensates formed by non-resonant optical pumping. Several pumped condensates phase lock through the polaritons they exchange \cite{Ohadi2016,Topfer2020}, and geometric arrangements of condensates produce vortex lattices in real space \cite{Wang2023,Tosi2012}. These vortices, however, form only where the condensates overlap. Adding vortices requires adding pumped condensates, and the size of the lattice is ultimately bounded by the polariton lifetime and by the distance over which phase locking survives. A large vortex--antivortex lattice in real space therefore requires an equally large and precisely controlled pump structure.

Momentum space offers a way around this limit. The same macroscopic wave function can be described equally well in momentum space. For condensates phase-locked at a few discrete sites, the momentum-space wave function factorizes into the envelope of a single condensate multiplied by a structure factor that depends only on the positions and relative phases of the sites. For three sites, this structure factor is exactly periodic and vanishes at the corners of each Brillouin zone, the $K$ and $K'$ points, with alternating winding of $+1$ and $-1$. A vortex--antivortex lattice with zero net vorticity therefore appears in momentum space. Its extent should be set not by the number of condensates but only by the momentum range that can be detected, so three pump spots suffice for a lattice that is, in principle, unbounded. The roles of the two spaces are reversed compared with a crystal: the three condensates act as the Fourier components of the momentum-space lattice, much as Bragg peaks reflect a real-space crystal. The phase locking between them, which results from their interaction, fixes the lattice. Any change in that interaction, through the relative phases or the shapes of the condensates, appears directly as a displacement or distortion of the momentum-space vortices.

Momentum-space vortex--antivortex pairs have been observed in photonic lattices, where they originate from the symmetry of the wave packet rather than from band topology \cite{Li2023}. Analogous lattices are known in optics from the interference of three waves \cite{Masajada2001}. In parallel work, Qin \textit{et al.} observed momentum-space vortices from a triad of polariton condensates confined in a hexagonal trap \cite{Qin2026}.

\setcounter{topnumber}{1} 

Here we generate the momentum-space lattice from three untrapped, ballistic polariton condensates \cite{Wertz2010,Cristofolini2013}, pumped at the vertices of an equilateral triangle on a GaAs-based microcavity. Interferometric reconstruction of the momentum-space phase reveals a vortex--antivortex lattice with 24 singularities spanning the 7 adjacent Brillouin zones. Its period is set by the pump separation, and a simple model of three in-phase condensates qualitatively reproduces it. The scheme requires no lithography, no trap and no band engineering, and the lattice can be reconfigured through the pump pattern alone.

For this experiment, we use a $3\lambda/2$ GaAs-AlGaAs based microcavity sample grown by metal organic chemical vapor deposition with three embedded pairs of AlGaAs quantum wells. The same sample was used in Refs.~\cite{Choi2022,Utesov2025,Utesov2026}. The sample was negatively detuned, so the lower branch polaritons showed more photonic behavior, resulting in a longer propagation length.

We cool the sample to 4~K using a cryostat and pump it with a continuous wave Ti:sapphire laser. We use an objective lens of numerical aperture 0.42 with $50\times$ magnification. The laser was tuned to a pumping energy of 1709~meV, which is 150~meV higher than the lower polariton energy. By employing a non-resonant continuous wave laser as the pumping beam, the system achieved a steady state in which the number of polaritons created by the pumping beam was in balance with the number of annihilated polaritons due to their finite lifetime.

Spatial and momentum distributions of the polaritons were obtained using a 4$f$ optical system. To modulate the real space pumping beam, we used a phase only spatial light modulator.

We pump three points that were equidistant from each other with a 1~\textmu m diameter pumping laser as shown in Figs.~\ref{fig:1}(a) and \ref{fig:1}(b), with separation distances of 13~\textmu m and 15.5~\textmu m, respectively. A feedback system is applied so that the three points are pumped with the same power, in which case, 1.8 times the threshold pumping power, 1.8~$P_\mathrm{th}$, is used. From the resulting photoluminescence (PL) data in Figs.~\ref{fig:1}(c) and \ref{fig:1}(d), clear bright lobes appear between the pumping spots due to the interferences between the polariton emissions with the well-defined phases. Because the created polaritons are ballistic, they are pushed out from the pumping spot and are more densely populated at the adjacent lobes toward the center. Also, a bright spot appears at the center of the momentum space of Figs.~\ref{fig:1}(e) and \ref{fig:1}(f), indicating that each spot has reached condensation and that the three condensates are phase-locked in an in-phase configuration. 

This is in stark contrast with the emission seen under the sub-threshold pumping. The real and momentum space data pumped with a vertex displacement of 13~\textmu m, and a pumping power of 0.4~$P_\mathrm{th}$ are shown in Figs.~\ref{fig:2}(a) and (b). The real space image reveals three relatively blurry emissions around the pumping spots with no interference patterns between the vertices. It is accompanied by a vague hexagonal structure in the momentum space and broad energy spectrum from its energy dispersion in Fig.~\ref{fig:2}(c). The dispersion at 1.8~$P_\mathrm{th}$ as seen in Fig.~\ref{fig:2}(d) marks a clear collapse into a single energy state providing further evidence of condensate formation.

 For the phase-locked modes, each pair of vertices in real space supports a standing wave, contributing a pair of counter propagating momentum components. In turn, the individual momentum components appear as six distinguishable first order lobes in the reciprocal space of the polariton PL. Through the mixing of the modes, the second and third order mode lobes are generated around the first order lobes. Thus, the resulting reciprocal space image is represented in Figs.~\ref{fig:1}(e) and \ref{fig:1}(f), forming a triangular lattice in the reciprocal space. Altering the separation distance in real space acts directly on the reciprocal lattice constant, rescaling the lattice while preserving its symmetry. The measured reciprocal lattice constant of the triangular lattice is 0.58~\textmu m$^{-1}$ for $d = 13$~\textmu m, and 0.45~\textmu m$^{-1}$ for $d = 15.5$~\textmu m, in agreement with the calculated value of $4\pi/\sqrt{3}d$.

In addition to the phase-locked modes, ballistic polaritons are pushed out from the pumping spots due to the reservoir interaction and form a ring at a higher momentum of around 1.7~\textmu m$^{-1}$, thereby modulating the intensity pattern of the lattice structure near the ring.

To experimentally extract the phase of the momentum space, we implement a Mach-Zehnder interferometer and acquire the interference pattern between the reciprocal PL and a Gaussian beam obtained by spatially filtering the real space of the PL as shown in Figs.~\ref{fig:3}(a) and \ref{fig:3}(c). Using Fourier transform filtering, we extract the corresponding phase map as shown in Figs.~\ref{fig:3}(b) and \ref{fig:3}(d) \cite{Takeda1982}.

From these maps, we can clearly see three vortex-antivortex pairs surrounding the central lobe, changing sign between adjacent lattice sites. Moreover, in the shrunken lattice of Fig.~\ref{fig:3}(d), 12 vortex-antivortex pairs are visible, surrounding not only the central lobe but also the six higher mode lobes. Their total charge sums to zero, consistent with the in-phase configuration reported by Qin {\it et al.} \cite{Qin2026}. Unlike real-space vortex lattices that are inherently confined to the pumping spots, this momentum-space topological structure is extended from the center.

To show that the periodic vortex-antivortex lattice is created entirely by the phase locking between the coupled condensates, we also model the intensity and the phase for the in-phase coupled triad structure which consists of a Gaussian component localized at the pump spot and a coupling cylindrical wave with wavenumber $k$. Here, by implementing the 2D Fourier transformation
\begin{equation}
\tilde{\psi}(\mathbf{k}) = \iint \psi(\mathbf{r})\, e^{-i\mathbf{k}\cdot\mathbf{r}}\, d^{2}r
\label{eq:1}
\end{equation}
to the real space model, we calculate the wavefunction of the momentum space. Consequently, the reciprocal space wavefunction is written as
\begin{equation}
\tilde{\psi}(\mathbf{k}) = A(\mathbf{k}) \sum_{j=1,2,3} e^{-i\mathbf{k}\cdot\mathbf{r}_{j}}
\label{eq:2}
\end{equation}
Here, the single-condensate envelope $A(\mathbf{k})$ is multiplied by the periodic structure factor depending on the vertex displacements $\mathbf{r}_{j}$. From this result, we find that the lobes located at the $\Gamma$ points acquire a $\pm 2\pi/3$ phase. Because the center of the momentum space has zero phase, the phase accumulates $\pm 2\pi$ on a closed circuit through the three lobes nearest to each Dirac point, therefore creating a vortex or an antivortex at the $K$ and $K'$ points. This is also true for the second and third order modes that surround the center, so the vortex--antivortex lattice is expected to extend throughout the momentum space rather than remaining localized near the center, as the real space vortex lattice does. 

Solving the driven-dissipative Gross-Pitaevskii equation coupled to the same geometry \cite{Wounters2007} as represented in Fig. ~\ref{fig:4}(a) (see supplementary materials) gives the same phase-locking in Fig. ~\ref{fig:4}(b), the momentum space vortex-antivortex lattice is reproduced as shown in Fig.~\ref{fig:4}(d), also supporting our experimental findings. We note the bright ring from the outflowing polaritons is visible in the simulated intensity of Fig. ~\ref{fig:4}(c), but does not limit the vortex lattice in Fig. ~\ref{fig:4}(d).

In summary, we have observed a vortex--antivortex lattice in the reciprocal space of an exciton polariton condensate, generated by the phase locking between the three ballistic polariton condensates. Three non-resonant pumping at the vertices of an equilateral triangle results in  ballistic polaritons that phase-lock into a single mode whose momentum-space representation is a triangular lattice with a $2\pi/3$ phase difference between neighboring lobes. As a result, there is a phase winding by $\pm 2\pi$ around every $K$ and $K'$ point. The lattice is periodic across the accessible momentum range, and has a period tunable through the pump-spot separation. Unlike real-space vortex lattices bounded by the condensate overlap, the momentum-space topology extends indefinitely in principle, with its observable extent set by the single-condensate envelope. Because it requires no lithography, no trap, and no engineered band structure, this approach provides a simple and reconfigurable route to momentum-space topological textures, with applications in structured-light generation and polariton-based topological photonics.

\begin{backmatter}

\bmsection{Funding}
This work was supported by the National Research Foundation of Korea (NRF) grant funded by the Korea government (MSIT) (RS-2022-NR070358, RS-2023-00256050, RS-2025-25455172, RS-2025-25464990) and International Research Center "Innovation Transportation and Production Systems" of the I-SITE CAP 20-25.

\bmsection{Supplemental document}
See Supplement 1 for supporting content.

\bmsection{Disclosures}
The authors declare no conflicts of interest.

\bmsection{Data availability}
Data underlying the results presented in this paper may be obtained from the authors upon reasonable request.

\end{backmatter}

\bibliographystyle{opticajnl}
\bibliography{references}

\end{document}